\documentclass[12pt]{revtex4}
\usepackage{amsmath,amssymb,bm}
\usepackage{graphicx}
\usepackage{hyperref,xcolor}

\DeclareGraphicsExtensions{.pdf,.png,.jpg,.eps}

\begin{document}

\title{Low-frequency vortex pairs as topological markers of nonphononic dynamics in amorphous active granular matter}
\author{Cunyuan Jiang}
\email{cunyuanjiang@zzu.edu.cn}
\affiliation{School of Physics, Zhengzhou University, Zhengzhou 450001, Henan, China}

\begin{abstract}
Nonphononic dynamical anomalies and large-scale collective behavior are experimentally observed in the amorphous phase of active granular matter driven by a Brownian vibrator. Through dynamical matrix decomposition and topological winding-number analysis, we identify low-frequency eigenmodes in the amorphous phase that exhibit additional, closely spaced vortex pairs with opposite winding numbers. These pairs occur in the same frequency range as the excess low-frequency vibrational density of states, providing an empirical topological characterization of the nonphononic eigenmodes. The amorphous and crystalline phases also differ in their time-accumulated displacement fields: the vortex number decays more slowly in the amorphous phase, and its average net vortex-count difference approaches \(+1\) at long observation times. A comparable long-time value is found in the active-fluid phase, whereas the crystalline average remains below unity. The net vortex-count difference and the integrated curl are used here as statistical descriptors of the displacement field, rather than as sufficient criteria for collective order. Our results establish vortex pairs as topological markers of the low-frequency nonphononic modes in the investigated amorphous phase and provide complementary frequency- and time-domain characterizations of large-scale rotational displacement patterns.
\end{abstract}
\maketitle

\section{Introduction}
Active particles and active matters have emerged as a promising multidisciplinary research area due to their rich nonequilibrium dynamics, collective behaviors, and complex emergent phenomena.\cite{PhysRevX.12.010501,Hallatschek2023,Shankar2022,Shaebani2020} A defining feature of active systems is the ability of individual particles to extract energy from their environment and convert it into persistent motion, a property referred to as activity. At the collective level, the competition between single particle activity and interparticle interactions gives rise to a variety of complex behaviors, including phase separation,\cite{PhysRevLett.108.235702} flocking,\cite{Chen2024,PhysRevLett.130.148202,Toner_2024} and self organization,\cite{Ziepke2022,Caprini2024} and vortex dominated swirlonic state.\cite{Brilliantov2020,Nuzhin2021} Among these, flocking represents a canonical form of collective motion dominated by activity, widely observed in systems ranging from bird flocks\cite{Caraco1980} and bacterial colonies\cite{Beer2019,PhysRevX.14.041006} to synthetic active matter with alignment\cite{Kumar2014} or chiral interactions.\cite{Chen2025,Kreienkamp_2022} Traditionally, alignment or chirality has been considered essential for the emergence of flocking. However, this perspective has been challenged by recent studies on attractive active Brownian particles,\cite{PhysRevLett.130.148202,Chen2024} where each particle is subject to a random active force alongside weak attractive and excluded volume interactions,\cite{RevModPhys.88.045006,Romanczuk2012,Shaebani2020} without any explicit alignment or chiral mechanism.

In a seminal work,\cite{PhysRevLett.130.148202} flocking in attractive active Brownian particles was shown to arise from the interplay between attraction and activity, leading to collective rotation and assembly. This phenomenon was subsequently observed in experiments using granular particles on a Brownian vibrator.\cite{Chen2024} By tuning the packing fraction and thus the interparticle interactions, the experimental results revealed that the onset of large-scale collective behavior is intimately linked to the phase of the system. In the crystalline phase, where interactions dominate, particles are confined to vibrations around fixed lattice positions, and collective dynamics are restricted to phonon modes (plane waves). Large-scale rotational displacement patterns were reported when the system transitioned to a fluidlike amorphous phase, where activity and structural rearrangements become increasingly important.\cite{Chen2024}

Such large-scale collective rotation exhibits considerable similarities with the concept of the swirlonic state developed previously.\cite{Brilliantov2020,Nuzhin2021} In the swirlonic state, active particles spontaneously form groups that orbit around their common center of mass, and the time evolution allows these groups to merge into larger ones.

While topological vortices have been documented in various active systems,\cite{doi:10.1073/pnas.2000061117,Doostmohammadi2016,zheng2025topologicalsignaturescollectivedynamics} including the dynamics of gases made of particles interacting dissipatively,\cite{Torres_2022} their relation to large-scale collective behavior, particularly in activity-driven nonequilibrium dynamics, remains an open question.\cite{Shankar2022} For example, collective motion and vortex pattern formation occur in granular media under swirling excitations.\cite{Torres_2022,52rv-8mpz} In passive matter, vortex pairs have been shown within the Berezinskii--Kosterlitz--Thouless (BKT) theory to govern phase transitions and anomalous behavior in two dimensional systems.\cite{doi:10.1142/8572} More recently, vortices have been implicated in generating nonphononic dynamical events in amorphous solids.\cite{Vaibhav2025,Wu2023} These advances in passive systems motivate a topological investigation of nonphononic dynamics in active Brownian particles using winding-number analysis.

To address this question, we analyze experimental data from active granular particles on a Brownian vibrator in both amorphous and crystalline phases.\cite{PhysRevLett.133.188302,Jiang2025,Chen2024} Dynamical properties, including the vibrational density of states (VDOS), are obtained by diagonalizing the displacement correlation matrix.\cite{PhysRevLett.133.188302,PhysRevLett.104.248305,PhysRevLett.105.025501} The VDOS of the amorphous phase exhibits an excess at low frequencies, deviating from the Debye prediction for phonons in crystals.\cite{https://doi.org/10.1002/andp.19123441404} Using winding-number analysis,\cite{Vaibhav2025,Wu2023} we find that the low-frequency eigenmodes of the amorphous phase contain additional vortex pairs with opposite winding numbers, a feature not prominent in the crystalline phase. We further compare the time evolution of defect statistics in the accumulated displacement fields. The amorphous phase retains more vortices at long observation times and develops an average net vortex-count difference close to \(+1\), accompanying the large-scale rotational displacement pattern. These results provide an empirical topological comparison of crystalline and amorphous dynamics without presuming that the net winding number alone demonstrates a particular form of collective order.

The general identification of collective order requires care. Flocking is commonly associated with long-range correlations and large-scale directed motion,\cite{PhysRevLett.130.148202,Chen2024,thecomment} whereas rotational states can additionally be characterized by circulation, angular motion, and vortex patterns. A nonzero integrated curl measures net circulation, and a nonzero winding number characterizes the vector-direction field along a contour; neither quantity alone establishes long-range correlations or directed motion. In the present work, we therefore use these quantities to describe the measured displacement fields and their rotational structure, while retaining large-scale collective behavior as the broader physical context rather than proposing a general criterion based on either quantity.

\section{Experimental setup and data analysis}
The experimental system consists of a horizontal layer of granular particles vertically driven by a sinusoidal oscillation with a fixed frequency \(f = 100\,\mathrm{Hz}\) and amplitude of \(0.062\,\mathrm{mm}\), generated by an electromagnetic shaker. To realize the amorphous phase, bidisperse particles are used with a size ratio of disk diameters \(d_{\mathrm{large}}/d_{\mathrm{small}} = 1.4\) and a number ratio \(N_{\mathrm{large}}/N_{\mathrm{small}} = 0.5\). For the crystalline phase, monodisperse small particles are employed. The particle motion is recorded using a Basler CCD camera (acA2040-180kc) at a frame rate of \(40\,\mathrm{frames/s}\) for durations of at least one hour. Further details regarding the experimental setup can be found in Refs.~\cite{PhysRevE.106.L052903,Chen2024,PhysRevLett.133.188302,Jiang2025,zheng2025topologicalsignaturescollectivedynamics}.

Dynamical analysis of the experimental data is performed using the displacement correlation matrix.\cite{PhysRevLett.104.248305,PhysRevLett.105.025501} Diagonalization of this matrix yields the eigenfrequencies \(\omega_i\) and the corresponding eigenvector fields \(\boldsymbol{u}_i\). The vibrational density of states (VDOS) is obtained as \(g(\omega)=\sum_i \delta_{\omega,\omega_i}\). Winding number analysis is conducted on coarse grained eigenvector fields \(\boldsymbol{u}(\boldsymbol{r})\) and displacement fields \(\boldsymbol{d}_t (\boldsymbol{r}) = \boldsymbol{d}_{t + t_0} (\boldsymbol{r}) - \boldsymbol{d}_{t_0} (\boldsymbol{r})\). The winding number is defined via the loop integral \(w = (1/2\pi) \oint \nabla \theta \cdot d\boldsymbol{l}\), where \(\theta(\boldsymbol{r}) = \arg[\boldsymbol{u}(\boldsymbol{d})(\boldsymbol{r})]\) represents the phase angle of the vector field \(\boldsymbol{u}(\boldsymbol{d})(\boldsymbol{r})\).\cite{Shankar2022} The integration loops are taken as the boundaries of coarse graining blocks to probe the spatial distribution of nontrivial winding numbers. By this definition, winding numbers of \(+(-) 1\) correspond to vortices and antivortices, respectively.\cite{Vaibhav2025,Wu2023,Shankar2022}

Under the standard conditions of winding-number analysis, the total winding number along a contour enclosing several isolated defects equals the sum of their individual winding numbers. This equality is confirmed in the analysis below. We use this additive property when interpreting the grid-based defect counts. In addition, average net vortex-count differences obtained from multiple time intervals are statistical quantities and need not be integers, even though the winding number of an individual defect is quantized.

\section{Vortices in eigenmodes and displacements}\label{Vortices in eigenmodes and displacements}
\begin{figure}[htb!]
    \centering
    \includegraphics[width=0.5\linewidth]{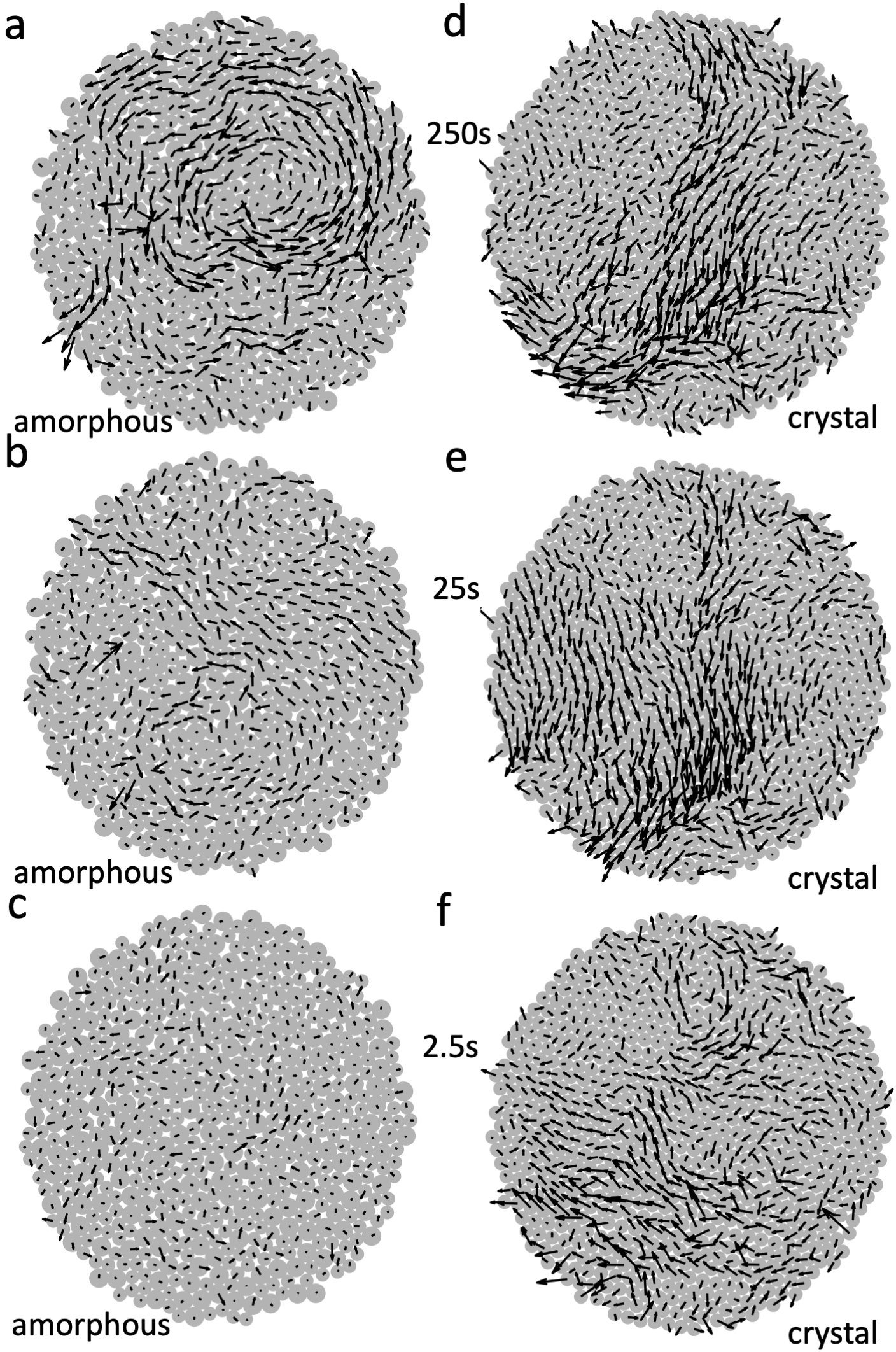}
    \caption{Displacement fields \(\boldsymbol{d}_t (\boldsymbol{r}) = \boldsymbol{d}_{t + t_0} (\boldsymbol{r}) - \boldsymbol{d}_{t_0} (\boldsymbol{r})\) for the bidisperse amorphous phase (a c) and crystalline phase (d f) at different observation times \(t = 250\,\mathrm{s}\), \(25\,\mathrm{s}\), and \(2.5\,\mathrm{s}\), respectively. Arrow lengths are enlarged by a factor of 10 for clarity. The packing fractions are \(\phi_A = 0.822\) for the amorphous phase and \(\phi_C = 0.820\) for the crystalline phase.}
    \label{figflocking}
\end{figure}

The displacement fields for both amorphous and crystalline phases under various observation times are shown in Fig.~\ref{figflocking}. As the observation time increases from \(\sim 2.5\,\mathrm{s}\) to \(\sim 250\,\mathrm{s}\), the amorphous phase gradually exhibits a large-scale rotational displacement pattern. In contrast, the crystalline phase with hexagonal lattice (lattice constant equal to one small particle diameter) displays typical collective behavior governed by phonon modes.

\begin{figure}[htb!]
    \centering
    \includegraphics[width=0.8\linewidth]{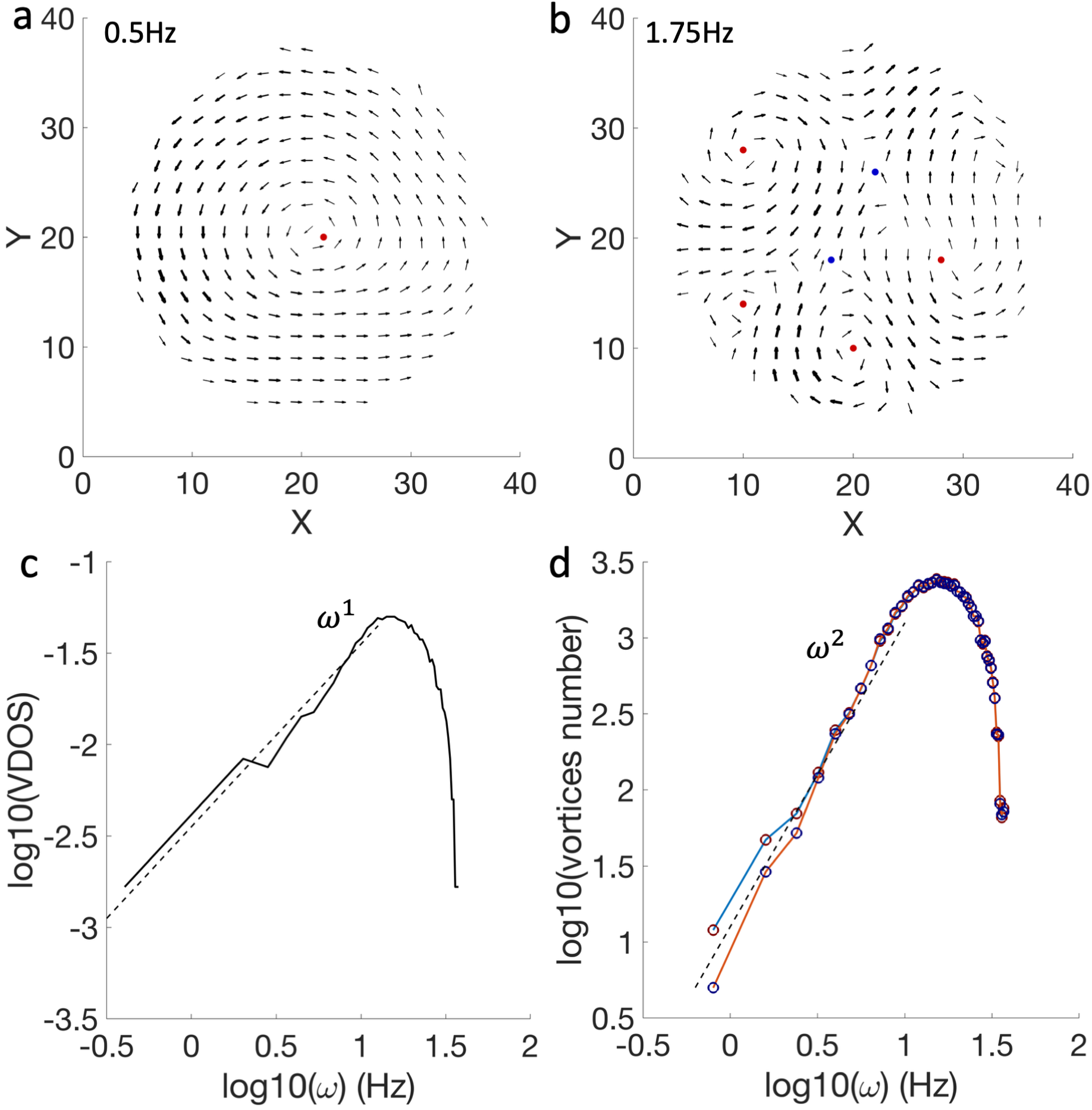}
    \caption{Eigenvector fields for the crystalline phase with packing fraction \(\phi = 0.804\) at eigenfrequencies (a) \(0.50\,\mathrm{Hz}\) and (b) \(1.75\,\mathrm{Hz}\). Vector thickness indicates magnitude, with thicker arrows corresponding to larger displacements. Red and blue points mark the positions of positive (vortices) and negative (antivortices) winding numbers, respectively. (c) VDOS and (d) number of vortices in eigenvector fields as functions of frequency. Red and blue distinguish positive and negative vortices. Dashed lines indicate the theoretical scaling laws expected for plane waves.}
    \label{figcrystal}
\end{figure}

While displacement fields characterize time accumulated observable collective behavior, dynamics are more conveniently analyzed in the frequency domain through eigenmodes. Unlike displacements, the eigenvectors of the dynamical matrix are mutually orthogonal, allowing for a mode by mode investigation. For the crystalline phase, the dynamical eigenvectors corresponding to low eigenfrequencies \(\omega_i = 0.5\,\mathrm{Hz}\) and \(1.75\,\mathrm{Hz}\) are shown in Figs.~\ref{figcrystal}(a) and (b), respectively. Red and blue points indicate the positions of vortices \((+1)\) and antivortices \((-1)\) respectively. A key observation is that vortices remain spatially separated, with an average distance that scales inversely with frequency. This behavior is characteristic of plane waves and consistent with findings reported in Ref.~\cite{Wu2023}. The VDOS, obtained by counting the distribution of eigenfrequencies, is presented in Fig.~\ref{figcrystal}(c). Below \(10\,\mathrm{Hz}\), the VDOS follows the Debye scaling law \(\propto \omega^1\) expected for phonons in crystals.\cite{https://doi.org/10.1002/andp.19123441404} The total number of vortices (both positive and negative) as a function of frequency is shown in Fig.~\ref{figcrystal}(d). The frequency dependence of the vortex count mirrors that of the VDOS. The observed scaling \(\propto \omega^2\) can be understood within the plane wave framework. For a linear dispersion relation \(\omega = c k\), where \(c\) is the speed of sound and \(k\) the wave vector, the characteristic size of a vortex is set by the wavelength \(\sim 1/k\). In two dimensions, the area occupied by a single vortex scales as \((1/k)^2 = c^2/\omega^2\). For a system of total area \(A\), the total number of vortices is approximately \(A \omega^2/c^2\), consistent with the \(\omega^2\) scaling observed experimentally in the crystalline phase.

Having established that the low frequency properties of the crystalline phase are well described within the plane wave framework, we now examine the amorphous phase, where these properties are expected to be violated.

\begin{figure}[htb!]
    \centering
    \includegraphics[width=0.8\linewidth]{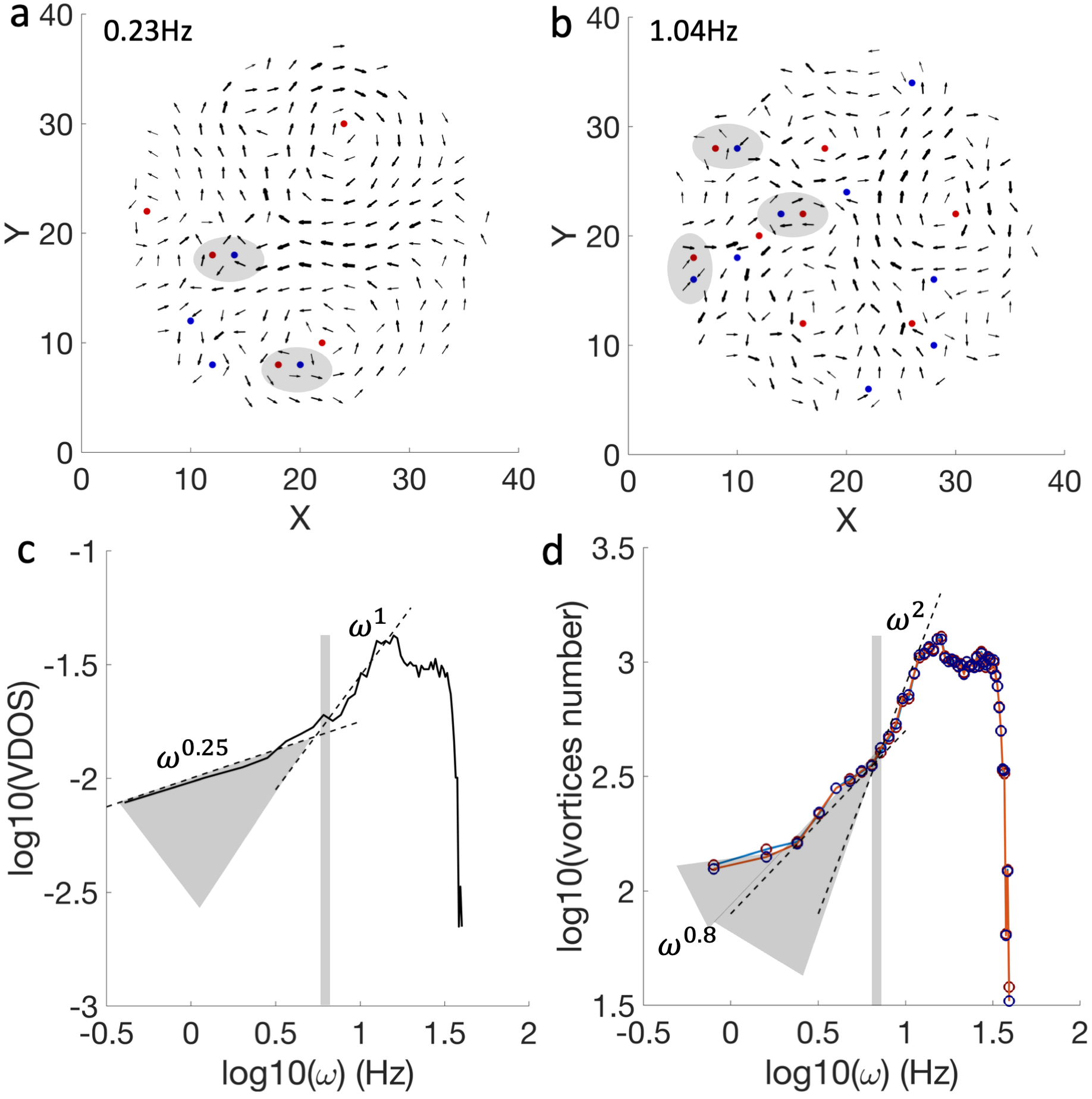}
    \caption{Eigenvector fields for the amorphous phase with packing fraction \(\phi = 0.822\) at eigenfrequencies (a) \(0.23\,\mathrm{Hz}\) and (b) \(1.04\,\mathrm{Hz}\). Red and blue points indicate positions of positive and negative vortices. Gray areas highlight representative vortex pairs. (c) VDOS and (d) number of vortices in eigenvector fields as functions of frequency. Dashed lines indicate scaling laws in different frequency regimes. Vertical gray lines mark the crossover frequency where scaling deviates from the purely phononic contribution.}
    \label{figamorphous}
\end{figure}

Figure~\ref{figamorphous} shows the low frequency (\(0.23\,\mathrm{Hz}\) and \(1.04\,\mathrm{Hz}\)) eigenvector fields with vortex distributions, VDOS, and vortex counts for the amorphous phase, arranged similarly to Fig.~\ref{figcrystal}. A striking departure from the crystalline behavior is immediately apparent in the vortex distributions. Unlike the well separated vortices characteristic of plane waves, the amorphous phase exhibits 'vortex pairs' consisting of closely spaced \((+1)\) and \((-1)\) vortices that almost touch each other. These pairs are highlighted by gray areas in Figs.~\ref{figamorphous}(a) and (b). The term vortex pair refers here to the close spatial arrangement of two opposite-charge defects. A loop enclosing both members of a pair and no other defects has zero total winding number, consistent with the additivity of winding numbers. This geometrical property does not by itself specify the spatial range of the associated displacement field.

To quantify the properties of vortex pairs and the anomalous dynamics of the amorphous phase, the VDOS and vortex number as functions of frequency are presented in Figs.~\ref{figamorphous}(c) and (d), respectively. The VDOS exhibits a crossover at \(\sim 5\,\mathrm{Hz}\). Above this frequency (but below the Van Hove peak at \(\sim 16\,\mathrm{Hz}\)), the phononic scaling \(\propto \omega^1\) holds, as in the crystalline phase. Below the crossover, the VDOS follows a much weaker scaling \(\propto \omega^{0.25}\), deviating significantly from the phononic contribution. The excess nonphononic VDOS, shaded in gray in Fig.~\ref{figamorphous}(c), decreases with decreasing frequency and vanishes above \(\sim 5\,\mathrm{Hz}\). The appearance of vortex pairs is closely associated with this anomalous low-frequency regime. The frequency dependence of the vortex count mirrors that of the VDOS across the entire frequency range. Between \(\sim 16\,\mathrm{Hz}\) and the crossover at \(\sim 5\,\mathrm{Hz}\), the phononic scaling \(\propto \omega^2\) holds. Below the crossover, an excess of vortices appears (shaded in gray), corresponding to a weaker scaling \(\propto \omega^{0.8}\) in the low-frequency region and a approximately constant vortex count at very low frequencies. The representative eigenvector fields show closely spaced opposite-charge pairs in the same regime. Previous studies have shown that the anomalous VDOS in such active Brownian particles originates from two sources: liquid like local diffusion\cite{Jiang2025} and quasilocalized vibrations.\cite{PhysRevLett.133.188302} Our observations complement these studies by identifying an empirical topological feature of the corresponding eigenvector fields. In this context, the vortex pairs serve as topological markers of the low-frequency nonphononic eigenmodes.

\begin{figure}[htb!]
    \centering
    \includegraphics[width=0.8\linewidth]{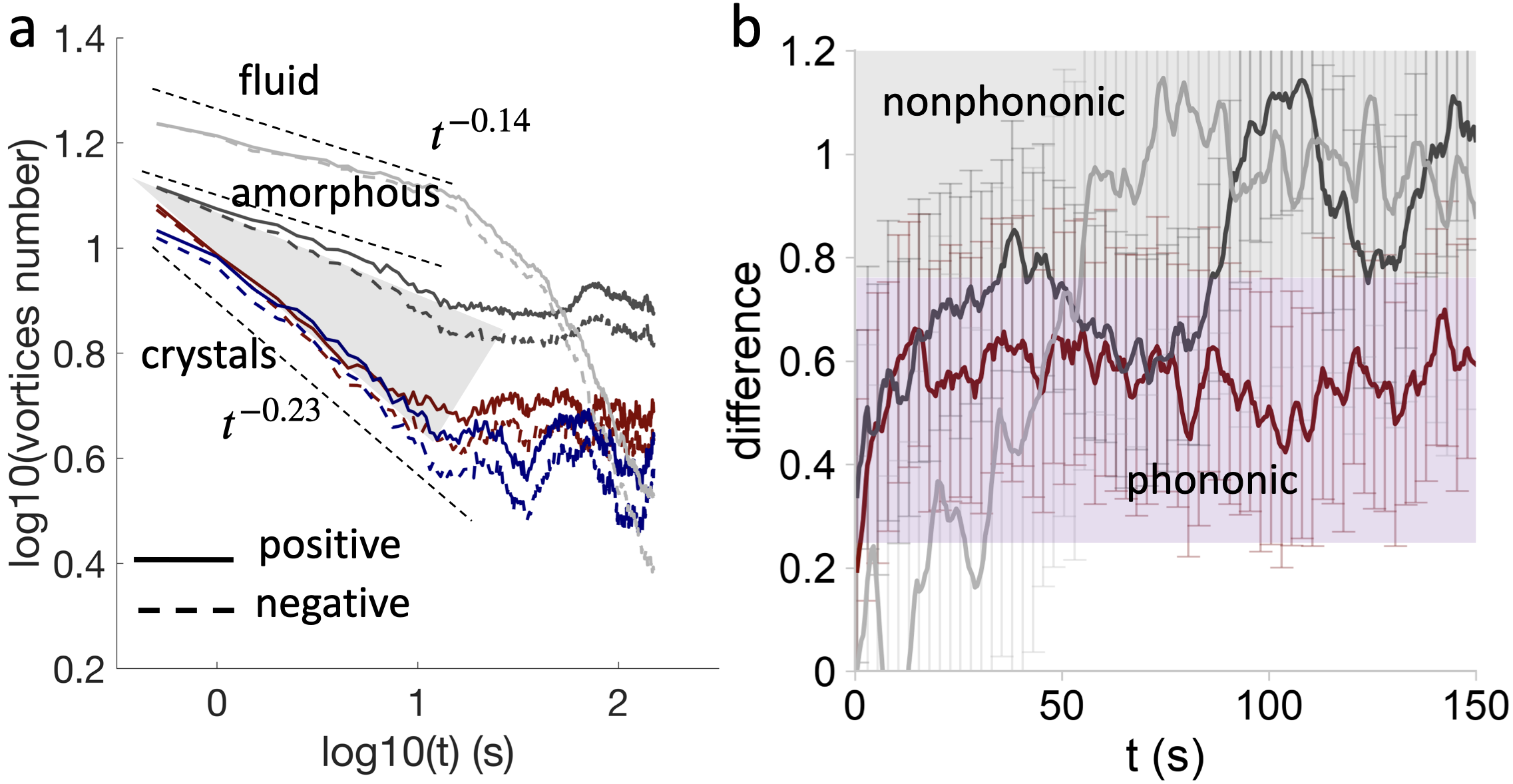}
    \caption{(a) Number of vortices in the displacement field \(\boldsymbol{d}_t (\boldsymbol{r}) = \boldsymbol{d}_{t + t_0} (\boldsymbol{r}) - \boldsymbol{d}_{t_0} (\boldsymbol{r})\) as a function of observation time \(t\) for the crystalline phase (darker red \(\phi = 0.804\) and blue \(\phi = 0.820\)), bidisperse amorphous phase (darker gray \(\phi = 0.822\)), and monodisperse active fluid phase (lighter gray \(\phi = 0.679\)). Solid and dashed lines distinguish positive and negative vortices, respectively. (b) Difference between the positive and negative vortex counts (positive minus negative) as a function of observation time for the three phases (crystal at \(\phi = 0.804\), amorphous solid, and fluid), shown in their corresponding colors. Error bars indicate the standard error of the mean (the standard deviation divided by the square root of the number of effective independent observation intervals). The background shading distinguishes the long-time regime, in which the average difference approaches unity for the amorphous and fluid data, from the regime with smaller net differences. All results are averaged over \(300\) partially overlapping time intervals sampled from the one-hour recordings. The number of effective independent observation intervals is obtained by dividing the total observation time by the interval length, \(150\,\mathrm{s}\) in this case. Non-integer values of the vortex-count difference result from averaging over multiple observation intervals.}
    \label{figdisplacement}
\end{figure}

The amorphous and crystalline phases also exhibit distinct time-dependent defect statistics in their accumulated displacement fields. Figure~\ref{figdisplacement}(a) shows the decay of vortex number with observation time.\cite{zheng2025topologicalsignaturescollectivedynamics} For the amorphous and crystalline phases, the decay follows distinct scaling laws: \(\propto t^{-0.14}\) and \(\propto t^{-0.23}\), respectively. Although the vortex numbers are comparable at short observation times, the amorphous phase retains more vortices as observation time increases, as highlighted by the gray region in Fig.~\ref{figdisplacement}(a). This time-domain distinction is qualitatively consistent with the different low-frequency eigenmode properties identified above. The scaling exponent depends only on the phase and is insensitive to the precise packing fraction, as demonstrated by the two crystalline curves (\(\phi = 0.820\) and \(0.804\)) following identical decay laws. At long observation times, the numbers of positive and negative vortices in the sampled region need not balance, as shown in Fig.~\ref{figdisplacement}(b). After approximately \(100\,\mathrm{s}\), the average net vortex-count difference stabilizes around \(+1\) for the amorphous phase. For the crystalline phase, the corresponding average stabilizes around \(+0.6\). These values result from averaging over time intervals and are reported as empirical displacement-field statistics. They are not interpreted here as quantized charges of individual configurations or as a universal topological order parameter.

For comparison with the large-scale collective behavior reported in the original experimental study,\cite{Chen2024} we also include results for the active fluid phase (monodisperse, with much lower packing fraction \(\phi = 0.679\) to prevent crystallization), shown in lighter gray in Fig.~\ref{figdisplacement}. This phase exhibits remarkable similarities to the high packing fraction amorphous phase. The vortex number decays significantly more slowly than in the crystalline phase and closely resembles the amorphous behavior for observation times below \(\sim 10\,\mathrm{s}\). Furthermore, the difference between positive and negative vortex counts stabilizes around \(+1\) after the same characteristic timescale as the amorphous phase. These common features distinguish the amorphous and fluid displacement-field statistics from those of the two crystalline data sets.

\section{Summary and Outlook}
In this work, we have systematically compared the dynamical and topological properties of amorphous and crystalline phases in active Brownian particles. The low-frequency dynamical anomaly characteristic of the amorphous phase is accompanied by an excess of vortex pairs with opposite winding numbers in the eigenvectors of the dynamical matrix. These pairs, which are not prominent in the crystalline reference modes, occur in the same frequency range as the excess VDOS and serve as empirical topological markers of the nonphononic eigenmodes.

In the accumulated displacement fields, the amorphous and fluid phases exhibit slower vortex-number decay than the crystalline phases on short observation timescales (\(\sim 10\,\mathrm{s}\)). At long observation times, their average net vortex-count difference approaches approximately \(+1\), compared with approximately \(+0.6\) in the crystalline data. The integrated curl independently quantifies the net circulation of the rotational displacement pattern. These frequency- and time-domain results establish empirical topological distinctions between the phases and provide a basis for further investigating nonphononic large-scale collective behavior in active matter, including rotational states discussed in relation to flocking.

We conclude by mentioning two remaining points. The first concerns
the handedness of the large-scale rotational behavior. The vibrator was
carefully leveled to minimize obvious experimental asymmetries, and both
clockwise and counterclockwise rotations were observed in different
realizations. The absolute global curl and the winding-number analysis
do not distinguish between these two senses of rotation; in particular,
both are compatible with the same \(+1\) vortex winding number. However,
small residual asymmetries in the experimental setup cannot be excluded,
and their possible influence on the selection of the rotation direction
has not been systematically investigated. Introducing controlled chiral
asymmetries could provide a useful extension of the present experiment
and may reveal additional collective phenomena in active granular matter.
Related effects have been reported in Ref.~\cite{pnas-liu}.

The second point concerns the status of the theoretical
interpretation. The empirical connection among the anomalous VDOS, the
vortex-pair statistics, and the time-dependent displacement fields is
supported by physical analogies and phenomenological correspondences.
For the crystalline phase, the observed scaling laws can be rationalized
within the plane-wave and Debye reference framework discussed above.
For amorphous systems, however, a rigorous analytical derivation of the
observed localized eigenmodes and vortex-pair statistics directly from
structural disorder remains difficult. Related challenges also arise in
passive disordered matter, where the origin of the excess low-frequency
VDOS has been debated for decades.\cite{Xi2026,Jiang_2026,pnas-flatmode}
The present topological characterization therefore provides a
phenomenological basis for future analytical descriptions, rather than
a formal mathematical proof that structural disorder necessarily
produces the observed eigenmodes.

\appendix

\section{Net circulation of the accumulated displacement field}\label{sec:curl}
Flocking is usually understood as long-range correlations and large-scale directed motion of active particles.\cite{PhysRevLett.130.148202,Chen2024,thecomment} In this appendix section, we provide evidence for the appearance of large-scale rotation in the amorphous phase over long observation times by calculating the global curl as in Ref.~\cite{Chen2024}. The global curl is used here as a measure of net circulation associated with the observed rotation, rather than as a general criterion for flocking. The reader is encouraged to refer to Ref.~\cite{Chen2024} for a more comprehensive discussion of flocking in the experimental system.

\begin{figure}[htb!]
    \centering
    \includegraphics[width=0.4\linewidth]{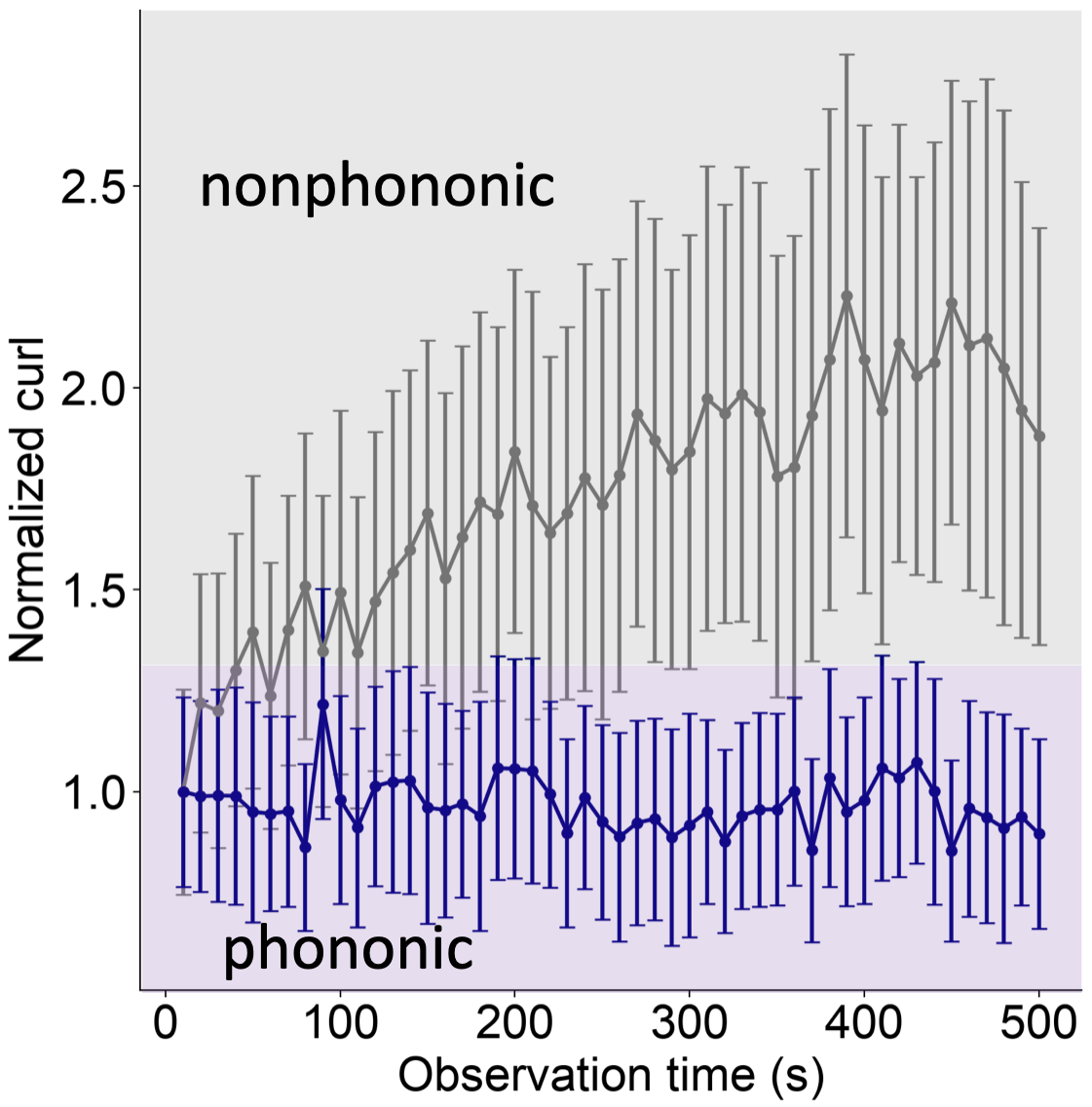}
    \caption{The global curl \(\Omega_t\) as a function of observation time for the amorphous phase (\(\phi = 0.822\), gray) and for the crystal phase (\(\phi = 0.804\), blue). The analysis is based on \(20\times20\) grid coarse-graining of the sample. The results are averaged over \(100\) observation periods distributed throughout the one-hour recording. Error bars denote the standard error of the mean, defined as the standard deviation divided by the square root of the number of effective independent observation intervals. The curves are normalized to their initial values. This normalization highlights the constancy of the total curl under phononic dynamics and its increase under nonphononic dynamics. }
    \label{figcurl}
\end{figure}

The curl of the displacement field \(\boldsymbol{d}_t (\boldsymbol{r}) = \boldsymbol{d}_{t + t_0} (\boldsymbol{r}) - \boldsymbol{d}_{t_0} (\boldsymbol{r})\) can be computed as follows,\cite{PhysRevLett.130.148202,Chen2024}
\begin{equation}
    \omega_t (\boldsymbol{r}) = \dfrac{\partial d_{t,y} (\boldsymbol{r})}{\partial x} - \dfrac{\partial d_{t,x} (\boldsymbol{r})}{\partial y}.
\end{equation}
Here \(t\) denotes the observation time. Its spatial integral, \( \Omega_t = \left| \int \omega_t (\boldsymbol{r}) \, d \boldsymbol{r} \right |\), measures the net circulation associated with the large-scale rotational displacement pattern shown in Fig.~\ref{figflocking}. The rotational behavior has no macroscopic chiral bias: clockwise and anticlockwise rotations occur in different observations. Taking the absolute value in the definition of \(\Omega_t\) includes both cases. Likewise, a vortex with winding number \(+1\) does not distinguish between these two senses of rotation.

In Fig.~\ref{figcurl}, we show the global curl \(\Omega_t\) as a function of observation time for both the amorphous and crystal phases. It can be seen that the global curl remains approximately constant in the crystal phase, while it increases in the amorphous phase over long observation times. This contrast characterizes the development of net circulation in the amorphous displacement field and is consistent with the large-scale rotation shown in Fig.~\ref{figflocking}. For short observation times (\(< 20\,\text{s}\)), the value of the global curl for the amorphous phase increases rapidly, and its growth becomes more gradual after approximately \(50\,\text{s}\). This timescale also approximately coincides with that over which the difference between positive and negative vortices stabilizes at \(1\), as shown in Fig.~\ref{figdisplacement}(b).

\section{Distribution of the net vortex-count difference}\label{sec:distribution}
\begin{figure}[htb!]
    \centering
    \includegraphics[width=0.4\linewidth]{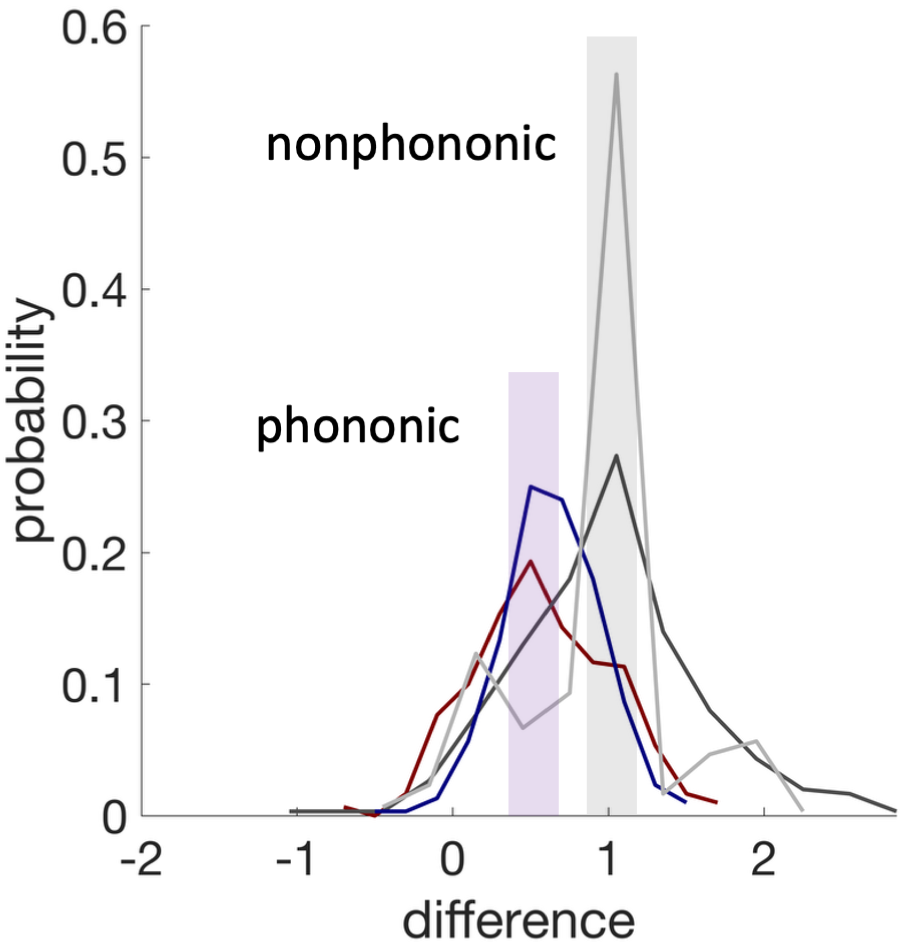}
    \caption{Distributions of the net vortex-count difference for the crystalline phase (red and blue, \(\phi=0.804\) and \(0.820\)), the amorphous phase (dark gray, \(\phi=0.822\)), and the fluid phase (light gray, \(\phi=0.679\)). Observation times are averaged from \(100\,\mathrm{s}\) to \(150\,\mathrm{s}\).}
    \label{figchargedistribution}
\end{figure}

The distributions of the positive-minus-negative vortex-count difference for the crystalline, amorphous, and fluid phases are shown in Fig.~\ref{figchargedistribution}. After averaging observations from \(100\,\mathrm{s}\) to \(150\,\mathrm{s}\), the amorphous and fluid distributions peak near \(+1\), while the crystalline distributions peak near \(+0.5\). These distributions provide a statistical comparison of the long-time displacement fields for the chosen coarse-graining and sampling protocol.

\section*{Acknowledgments}
This work is supported by experimental data analyzed during the author's PhD studies. The author would like to thank his former collaborators, Jie Zhang, Matteo Baggioli, Yangrui Chen, and Zihan Zheng at Shanghai.


%

\end{document}